\documentclass[aps,prl,twocolumn,superscriptaddress]{revtex4}
\usepackage{epsf,graphicx}
\usepackage{amssymb}
\usepackage{amsmath}
\usepackage{amsthm}
\usepackage{latexsym,bm,array,amsfonts,multirow}
\usepackage{color}
\usepackage{ulem}
\usepackage{braket}

\usepackage{xcolor}

\begin{document}

\title{Universal Behavior of Transport Properties in Infinite-Layer Nickelates}
\author{Zeyu Kang}
\affiliation{Beijing National Laboratory for Condensed Matter Physics and Institute of
	Physics, Chinese Academy of Sciences, Beijing 100190, China}
\affiliation{University of Chinese Academy of Sciences, Beijing 100049, China}
\author{Yi-feng Yang}
\email[]{yifeng@iphy.ac.cn}
\affiliation{Beijing National Laboratory for Condensed Matter Physics and Institute of
Physics, Chinese Academy of Sciences, Beijing 100190, China}
\affiliation{University of Chinese Academy of Sciences, Beijing 100049, China}
\date{\today}

\begin{abstract} 
We report the discovery of a universal exponential temperature scaling of the transport properties over broad intermediate temperature and doping ranges in infinite-layer nickelate superconductors. Our study is motivated by the Mott-Kondo scenario proposed earlier to explain the low-temperature upturn of the resistivity and the corresponding signature in the Hall coefficient. Our analysis of the existing resistivity and Hall coefficient data reveals a crossover from Kondo to Mott-like behavior with increasing hole doping in a variety of infinite-layer nickelate compounds, thus providing a unified explanation for their complex transport properties. In the Mott-like regime, both the conductivity and the Hall coefficient exhibit clear exponential temperature dependence, resembling that observed in hole-doped cuprates. On the other hand, the extracted temperature scales show no systematic suppression with hole doping, in contrast to those in cuprates. Our findings reveal both similarities and differences between the two superconducting families and urge for further spectroscopic studies. 
\end{abstract}
\maketitle

The discovery of infinite-layer nickelate superconductivity~\cite{Li2019Nature} has stimulated extensive exploration concerning its underlying electronic structures and pairing mechanism~\cite{Hepting2020ONatMater,Wu2020PRB,Jiang2020PRL,Karp2020PRX,Goodge2021PNAS,Liu2021PRB,Been2021PRX,Lu2021Science,Yang2022FP,Li2024PRL,Parzyck2025PRX}. Given the 3$d^9$ configuration of Ni$^{1+}$ ions, some argued their resemblance to the high-$T_c$ cuprates~\cite{Anisimov1999PRB,Kitatani2020npjQM,Botana2020PRX,Sun2023AdvMater,Ding2024NSC}, while others pointed out the importance of the interstitial $s$-orbital and its Kondo coupling to Ni-$d_{x^2-y^2}$ spins on the NiO$_2$ plane~\cite{Zhang2020PRB,Wang2020PRB,Gu2020CommunPhys,Li2025PRL}. While experiments remain debated concerning the superconducting gap structures~\cite{Gu2020NC,Ji2023NC,Chow2023arXiv,Cheng2024NatMater,Ranna2025PRL,Harvey2025PNAS}, the normal-state properties also have not been thoroughly explained. 

In this work, we report the discovery of universal scaling behaviors in transport properties of infinite-layer nickelate compounds. Our study is motivated by the Mott-Kondo scenario proposed earlier to explain the low-temperature upturn of the resistivity and its corresponding contribution to the Hall coefficient~\cite{Zhang2020PRB}. Questions remain how such Kondo physics may persist upon hole doping as the number of conduction electrons decreases and more Ni-$d_{x^2-y^2}$ holes are doped into the NiO$_2$ plane. A natural expectation is that the system may undergo a crossover from Kondo to Mott-like behaviors, with the latter resembling those observed in hole-doped cuprates. However, in what respects they resemble each other remains unclear, and experimental evidence is still lacking.

\begin{figure}[t]
    \centering\includegraphics[width=.98\columnwidth]{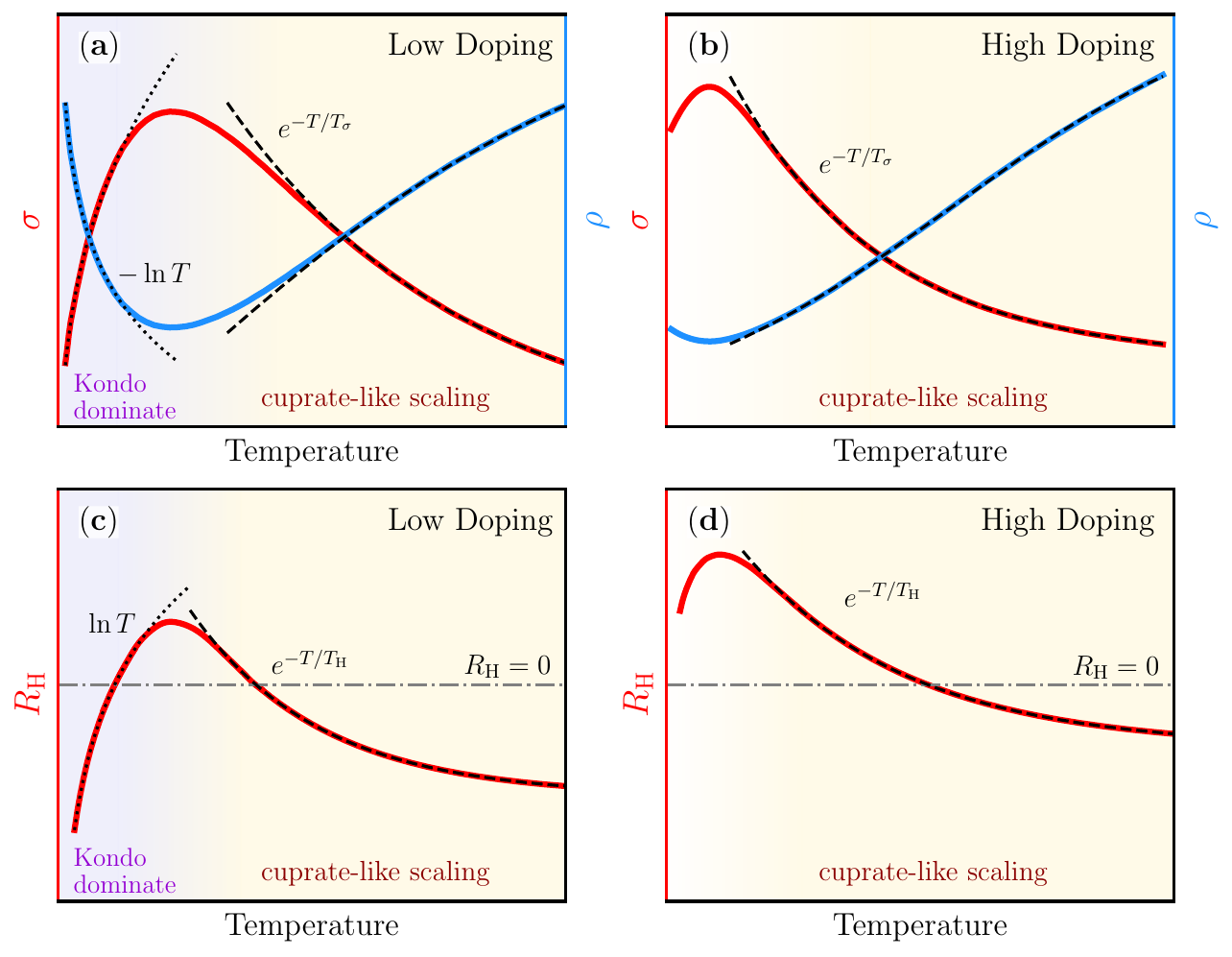}
    \caption{\textbf{Schematic transport signatures of the Mott-Kondo crossover in infinite-layer nickelates.}
    (a),(b) Temperature dependence of the longitudinal resistivity $\rho$ and conductivity $\sigma=\rho^{-1}$ at low and high hole doping, respectively.
    (c),(d) Corresponding Hall coefficient $R_{\mathrm H}$ at low and high doping. At low doping, dotted lines mark the low-temperature logarithmic resistivity upturn and Hall coefficient downturn associated with Kondo scattering. The dashed lines indicate the cuprate-like exponential temperature scaling of $\sigma$ and $R_{\mathrm H}$ at intermediate temperatures. The purple and yellow  regions represent the Kondo-dominated and Mott-dominated regimes, respectively.}
    \label{fig1}
\end{figure}

\begin{figure*}[t]
    \centering\includegraphics[width=14cm]{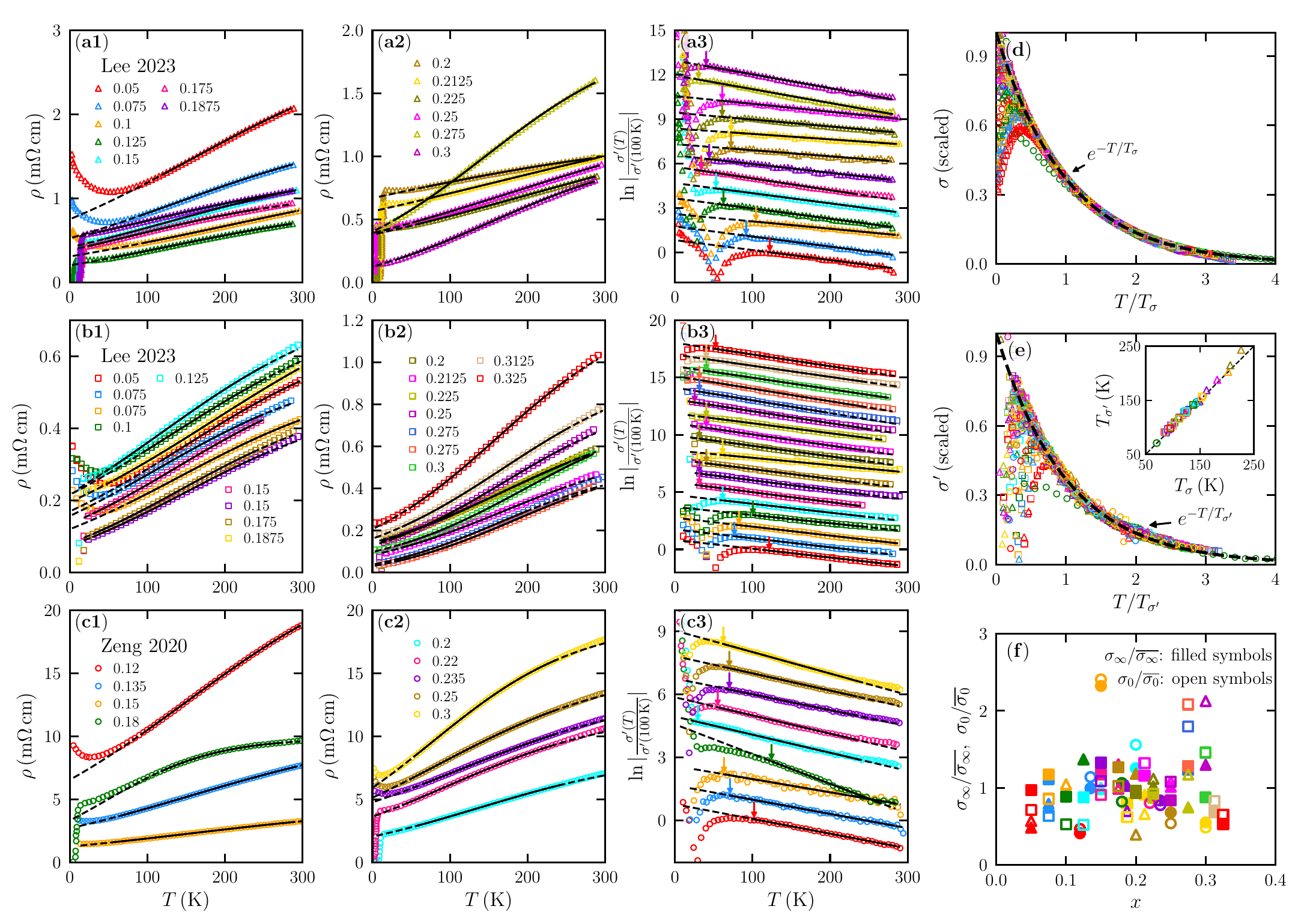}
    \caption{\textbf{Exponential scaling of the longitudinal conductivity in NSNO.} The resistivity data are reproduced from Ref. \cite{Lee2023Nature} in (a1,a2) and (b1,b2) for two different sample series and from Ref. \cite{Zeng2020PRL} in (c1,c2). The data for repeated $x$ values in (b1) and (b2) are from different films with the same Sr doping. The data of two samples in Ref. \cite{Zeng2020PRL} are severely covered by other data and hence not reproduced here. For clarity, the $x=0.1$, 0.125, and 0.3 data in (a1) and (a2) are shifted downward by 0.1; the $x=0.075$ and 0.2125 data in (b1) and (b2) are shifted downward by 0.02; the $x=0.15$ (purple), 0.175, and 0.275 data in (b1) and (b2) are shifted downward by 0.04; the $x=0.235$ data in (c2) are shifted upward by 1. Solid lines are theoretical fits over the selected temperature intervals. Dashed lines are extrapolations to show the deviation outside the intervals. (a3),(b3),(c3) show the logarithm of the absolute values of the temperature derivative of the conductivity divided by their values at $100\,$K, shifted successively upward for clarity. The arrows mark the deviation at lower temperatures. Solid lines are linear fits whose slopes yield $-1/T_{\sigma'}$. (d),(e) Collapse of the conductivity data and its temperature derivative onto the simple exponential function marked by the dashed lines. The inset in (e) compares the extracted temperature scales, $T_\sigma$ and $T_{\sigma'}$, showing their good agreement. (f) Doping dependence of the extracted fitting parameters $\sigma_\infty$ (filled symbols) and $\sigma_0$ (open symbols), normalized by their respective doping average, $\overline{\sigma_\infty}$ and $\overline{\sigma_0}$, obtained for each sample series.}
    \label{fig2}
\end{figure*}

Recently, it has been found that the transport properties of correlated insulators and hole-doped cuprates may exhibit unusual exponential scaling over a wide range of intermediate temperatures~\cite{Yang2020PRL,Yang2023CuHall, Yang2023CuNernst, Kang2026}. The scaling is independent of material details but results solely from a finite-energy constraint, namely,
\begin{equation}
\sigma_{\mu\nu}^{(\alpha)}    \approx (-1)^{\alpha} \int_{|\omega|<D} d\omega \left[-\frac{\partial f(\omega)}{\partial\omega}\right]\left(\frac{\omega}{T}\right)^\alpha \phi_{\mu\nu}(\omega,T),
\end{equation}
where $f(\omega)$ is the Fermi-Dirac distribution function, $\phi_{\mu\nu}(\omega,T)$ is the transport kernel, and the indices $\mu$ and $\nu$ denote spatial directions. The superscripts $\alpha=0,\,1,\,2$ correspond to the (Hall) conductivity $\sigma_{\mu\nu}$, the thermoelectric (Hall) conductivity $\alpha_{\mu\nu}$, the thermal (Hall) conductivity $\kappa_{\mu\nu}/T$, respectively. In correlated insulators, the energy window reflects the range of nonzero Berry curvatures such that the kernel is negligible outside \cite{Yang2020PRL}. While in hole-doped cuprates, it is potentially related to the pseudogap, which suppresses the quasiparticle scattering. Then under the relaxation-time approximation, the semi-classical Boltzmann equation predicts that the kernel function satisfies $\phi_{\mu\nu}\propto \tau^{2-\delta_{\mu\nu}}$, where $\tau$ is the relaxation time. Thus, if the quasiparticle scattering rate is strongly suppressed inside the energy window $\omega\in[-D,D]$, the transport is approximately determined by the low-energy scattering, predicting the exponential temperature scaling in the intermediate temperature range \cite{Yang2023CuHall, Yang2023CuNernst, Kang2026}. The exponential scaling has been successfully confirmed in the Hall, Nernst, and longitudinal transport, covering nearly fifty compounds of different chemical composition across all seven families of hole-doped cuprates~\cite{Yang2023CuHall, Yang2023CuNernst, Kang2026}. It is therefore intriguing to see if similar scaling might exist and reveal the Mott physics in infinite-layer nickelate systems.

Our key proposal is summarized in Fig. \ref{fig1}. Since transport measurements have mostly been reported for the Hall coefficient and longitudinal resistivity, we only focus on these two quantities. However, as in cuprates, the exponential scaling can also be applied to other transport properties. Our prediction here is based on the coexistence of two types of charge carriers, the conduction electrons and the Ni-3$d_{x^2-y^2}$ holes~\cite{Ding2024NSC,Li2020PRL}. This indicates two-component behaviors for transport properties, one component from conduction electrons that are scattered by the localized Ni-3$d_{x^2-y^2}$ moments, contributing Kondo-like behavior at low temperatures, while the other from Ni-3$d_{x^2-y^2}$ holes which, to the lowest order approximation, may exhibit similar exponential scaling as in the hole-doped cuprates. Thus, for small doping, the transport properties should contain a Kondo component at low temperatures, with the longitudinal resistivity, $\rho\sim -\ln T$, and the Hall coefficient, $R_H\sim \rho$, which have previously been confirmed~\cite{Zhang2020PRB,Shao2023NSR}. But for larger doping or higher temperature, where the Kondo scattering is suppressed, the cuprate-like behavior may dominate, showing prominent exponential temperature scaling in both the longitudinal conductivity and the Hall coefficient, namely,
\begin{align}
\sigma(T)&\approx\sigma_\infty+\sigma_0 e^{-T/T_\sigma},\nonumber\\
R_\mathrm{H}(T)&\approx R_\infty+R_0 e^{-T/T_\mathrm{H}},
\end{align}
where $\sigma_\infty$ and $R_\infty$ denote background contributions assumed to be approximately constant, $\sigma_0$ and $R_0$ represent the amplitudes of the exponential scaling, and $T_\sigma$ and $T_\mathrm{H}$ are the temperature scales governing the exponential decay. Note that $T_\sigma$ and $T_\mathrm{H}$ have no microscopic meaning, but incorporate the temperature-dependent factors in their respective kernel functions ~\cite{Yang2023CuNernst,Kang2026}.

\begin{figure}[t!]
    \centering\includegraphics[width=\columnwidth]{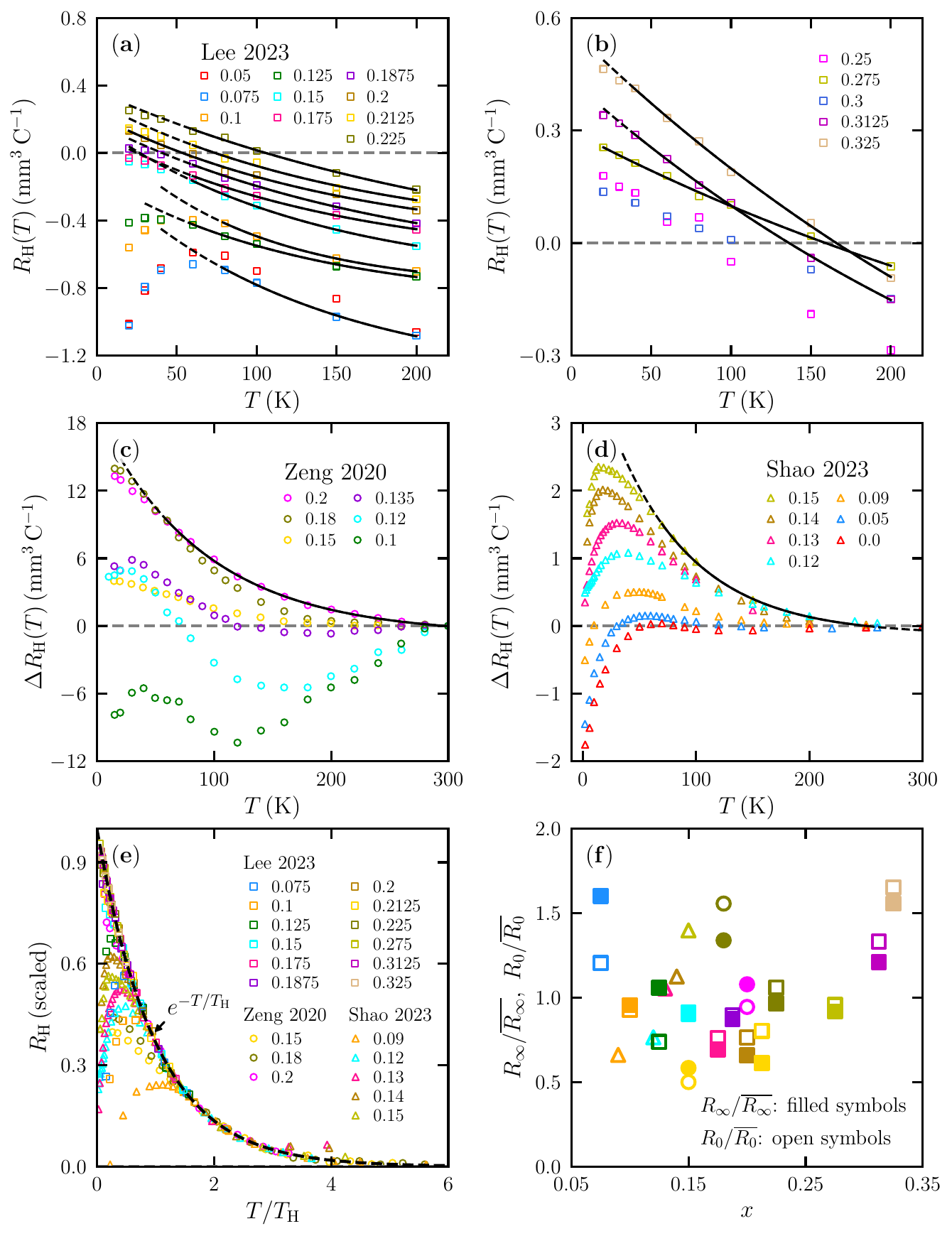}
    \caption{\textbf{Exponential scaling of the Hall coefficient in NSNO.} The experimental data are reproduced from Ref. \cite{Lee2023Nature} in (a),(b), Ref. \cite{Zeng2020PRL} in (c), and Ref. \cite{Shao2023NSR} in (d). The data in (c) and (d) are shown after subtracting their room temperature values. The data of 5 samples in Ref. \cite{Zeng2020PRL} are severely covered by other data and hence not reproduced here. The $x=0.175$ data in (a) are shifted downward by 0.07; the $x=0.225$, 0.275, and 0.3125 data in (a) and (b) are shifted upward by 0.1; and the $x=0.325$ data in (b) are shifted upward by 0.2. Solid lines are the exponential fits, while dashed lines are extrapolations indicating the deviation. For clarity, only the fits to the highest-doping samples are shown in (c) and (d). (e) Collapse of the Hall coefficient data onto the simple exponential function $\exp(-T/T_{\mathrm H})$ (dashed line) for $x\ge0.075$ in (a) and (b), $x\ge0.15$ in (c), and $x\ge0.09$ in (d). The data at lower dopings are more complex and cannot be fitted straightforwardly. The data for $x = 0.25$ and $0.3$ in (b) are excluded because of insufficient quality for reliable fits. (f) Doping dependence of the extracted fitting parameters $R_\infty$ (filled symbols) and $R_0$ (open symbols), normalized by their respective doping average, $\overline{R_\infty}$ and $\overline{R_0}$, obtained for each sample series. The $R_\infty$ results are not shown for the fittings from (d) because the data were only reported relative to the room temperature values.}
    \label{fig3}
\end{figure}

We now apply the formulas to the transport experiments in Nd$_{1-x}$Sr$_x$NiO$_2$ (NSNO) and other compounds including Sr or Ca doped LaNiO$_2$ (LSNO/LCNO) or PrNiO$_2$ (PSNO/PCNO) as well as the off-stoichiometric PrNiO$_2$. We identify the exponential temperature scaling in the longitudinal conductivity, its  temperature derivative, and the Hall coefficients, and demonstrate a clear crossover from the Kondo behavior at low temperature and low doping to the cuprate-like scaling behavior over broad temperature and doping ranges. Our results provide a unified explanation of the anomalous transport properties in the infinite-layer nickelates and clarify how the electron and hole carriers govern their low-energy transport upon doping in comparison with the hole-doped cuprate families. Our predicted scaling behaviors may be further verified in other transport properties to be investigated in  future experiments.

\begin{figure*}[t]
    \centering\includegraphics[width=14cm]{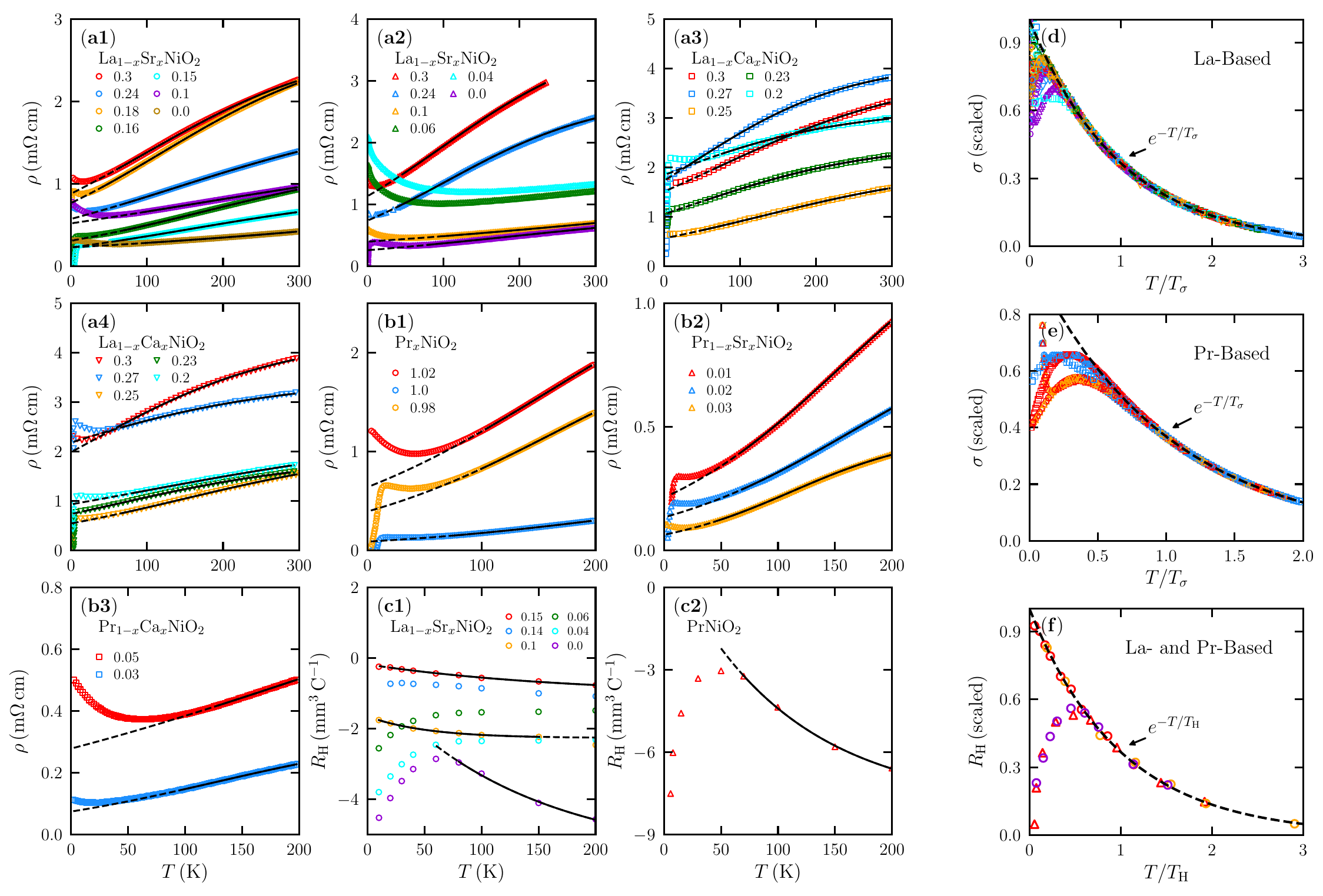}
    \caption{\textbf{Exponential scaling of the conductivity and Hall coefficient in La- and Pr-based infinite-layer nickelates.}
    The resistivity data are reproduced for LSNO from Ref. \cite{Osada2021AdvMater} in (a1,a2), for LCNO from Ref. \cite{Zeng2022AdvMater} in (a3,a4), and for off-stoichiometric Pr$_x$NiO$_2$, PSNO, and PCNO from Ref. \cite{Li2026arXiv} in (b1-b3). The Hall coefficient data are reproduced for LSNO from Ref. \cite{Osada2021AdvMater} in (c1) and for PrNiO$_2$ from Ref. \cite{Li2026arXiv} in (c2). Solid lines are theoretical fits and the dashed lines are extrapolations showing the deviation. (d),(e) Collapse of the conductivity data for La- and Pr-based samples onto the simple exponential function $\exp(-T/T_{\sigma})$ (dashed line). (f) Collapse of the Hall coefficient data for La$_{1-x}$Sr$_x$NiO$_2$ ($x=0$, $0.10$, and $0.15$) and PrNiO$_2$ samples onto the exponential function $\exp(-T/T_{\mathrm H})$ (dashed line).}
    \label{fig4}
\end{figure*}

\textit{Nd$_{1-x}$Sr$_x$NiO$_2$.}
We first analyze the data of NSNO, where both the longitudinal resistivity and the Hall coefficient have been reported. The resistivity data are reproduced in Fig. \ref{fig2} for Sr doping from $x=0.05$ to 0.325~\cite{Lee2023Nature, Zeng2020PRL}. The solid lines in the resistivity plots indicate the fitting curve applying the exponential function to the conductivity $\sigma=\rho^{-1}$, while the dashed lines are extrapolations highlighting the deviation outside the fitting intervals. In all samples, we find excellent agreement over a wide intermediate temperature range from approximately $40\,\text{K}$ up to $250\,\text{K}$. The low-temperature departure comes mostly from the resistivity upturn due to incoherent Kondo scattering (low doping side) or disorder (high doping side). The fit covers the so-called power-law scaling region typically used to identify a strange metal or non-Fermi liquid (NFL) phase, suggesting an alternate explanation of the so-called NFL behaviors, while the true strange metal phase might only occur at even higher temperatures. In fact, previous power-law analyses of the resistivity revealed a varying exponent with doping~\cite{Hsu2021PRResearch,Lee2023Nature,Hsu2024NC,Pan2026PRB}, different from the strange metal phase in hole-doped cuprates.

To demonstrate the reliability of our exponential fit, we further analyze the temperature derivative of the conductivity. The exponential scaling formula, $\sigma(T) \approx \sigma_\infty + \sigma_0 e^{-T/T_\sigma}$, implies its temperature derivative $\sigma^\prime(T) \approx -(\sigma_0/T_\sigma)e^{-T/T_\sigma}$, which shares the same exponential scaling and characteristic temperature. Without the background term, we obtain a simple linear-in-temperature relation,
\begin{equation}
    \ln\left|\frac{\sigma'(T)}{\sigma'_{\mathrm{ref}}}\right|
    \sim -\frac{T}{T_\sigma},
\end{equation}
where $\sigma'_{\mathrm{ref}}$ is the reference data chosen at 100 K in this analysis. Indeed, as plotted in Fig. \ref{fig2}(a3-c3), we find good linear behavior over wide intermediate temperature ranges, demonstrating the proposed exponential scaling in resemblance of hole-doped cuprates. This analysis also suggests a different way to estimate the characteristic temperature scale ($T_{\sigma'}$). In the inset of Fig. \ref{fig2}(e), they are compared with those ($T_\sigma$) estimated directly from the conductivity scaling and show good agreement.

To better visualize the scaling, we plot in Figs. \ref{fig2}(d) and \ref{fig2}(e) the scaled conductivity $\sigma(T)$ and temperature-derivative $\sigma'(T)$ as functions of $T/T_\sigma$ and $T/T_{\sigma'}$, respectively. We find good collapse of both datasets onto the simple exponential function. In most cases, the deviation occurs near the low-temperature maximum. Only for the $x=0.18$ sample in Fig. \ref{fig2}(c3) does the deviation occur at a much higher temperature, whose origin has yet to be clarified. For completeness, the extracted fitting parameters $\sigma_\infty$ and $\sigma_0$, after normalized by their respective doping average for each sample series, are also plotted in Fig. \ref{fig2}(f) as functions of the Sr doping. Despite substantial differences in the magnitudes of the raw data, both normalized parameters exhibit roughly dome-like behavior with Sr doping. This, together with the overall scaling collapse, suggests a common microscopic mechanism for the longitudinal transport of infinite-layer nickelates.

The Hall coefficient data for NSNO are reproduced in Fig.~\ref{fig3} from three independent experiments~\cite{Lee2023Nature, Zeng2020PRL,Shao2023NSR}. The solid lines represent exponential fits to the data. For clarity, only the fits for the highest doping levels are shown in Figs.~\ref{fig3}(c) and \ref{fig3}(d). Again, we see good agreement over a wide intermediate temperature range from approximately 50 K up to the highest measured temperature where the deviation becomes indiscernible due to the reduced magnitude of the data. At lower temperature, the Hall coefficient exhibits a broad maximum and then decreases with decreasing temperature. The latter has been shown to scale with the resistivity upturn \cite{Zhang2020PRB} and hence attributed to the Kondo scattering~\cite{Shao2023NSR}. As the hole doping reduces, the exponential contribution drops, while the Kondo contribution becomes dominant gradually, featuring a Mott-Kondo crossover with lowering dopings. The overall exponential scaling of the Hall coefficient is best visualized in Fig. \ref{fig3}(e), where the data for $x\ge0.075$ from Figs. \ref{fig3}(a) and \ref{fig3}(b), $x\ge0.15$ from Fig. \ref{fig3}(c), and $x\ge 0.09$ from Fig. \ref{fig3}(d) are scaled and plotted against $T/T_{\mathrm H}$. Due to insufficient quality for reliable fits, the data for $x=0.25$ and 0.3 in Fig. \ref{fig3}(b) are omitted. Again, we find good collapse of all datasets on the same exponential scaling function at intermediate temperatures, while the complex temperature dependence at lower doping reflects the competition between Mott and Kondo physics. Figure \ref{fig3}(f) plots the extracted fitting parameters (also normalized) as functions of Sr doping, However, the results spread over a wide range and show no general trend across all three sample series, indicating different background contributions that have yet to be clarified.

\textit{Other compounds.}
We next apply the same scaling analysis to other infinite-layer nickelates including LSNO \cite{Osada2021AdvMater}, LCNO \cite{Zeng2022AdvMater}, PSNO, PCNO, and off-stoichiometric PrNiO$_2$ \cite{Li2026arXiv}. The experimental data are reproduced in Fig. \ref{fig4}(a-c). Most existing data involve the resistivity and only very few Hall data are reported. Again, the solid lines show our theoretical fits, while the dashed extrapolations highlight the departure outside the fitting intervals. As in NSNO, most samples show good agreement over the wide intermediate temperature range, except for the $x = 0.04$ and $0.06$ samples in Fig. \ref{fig4}(a2) for reasons that remain unclear. The resistivity for more lightly doped LCNO samples exhibits insulating behavior and is therefore omitted here. Figures~\ref{fig4}(c1) and \ref{fig4}(c2) reproduce the Hall coefficient data reported in the literature. Although the data were obtained at only a few points, one can still identify clear exponential temperature dependence, as shown by the solid lines for the $x = 0.0$, $0.1$, and $0.15$ LSNO samples in Fig. \ref{fig4}(c1) and the PrNiO$_2$ samples in Fig. \ref{fig4}(c2).

\begin{figure}[t]
    \centering\includegraphics[width=\columnwidth]{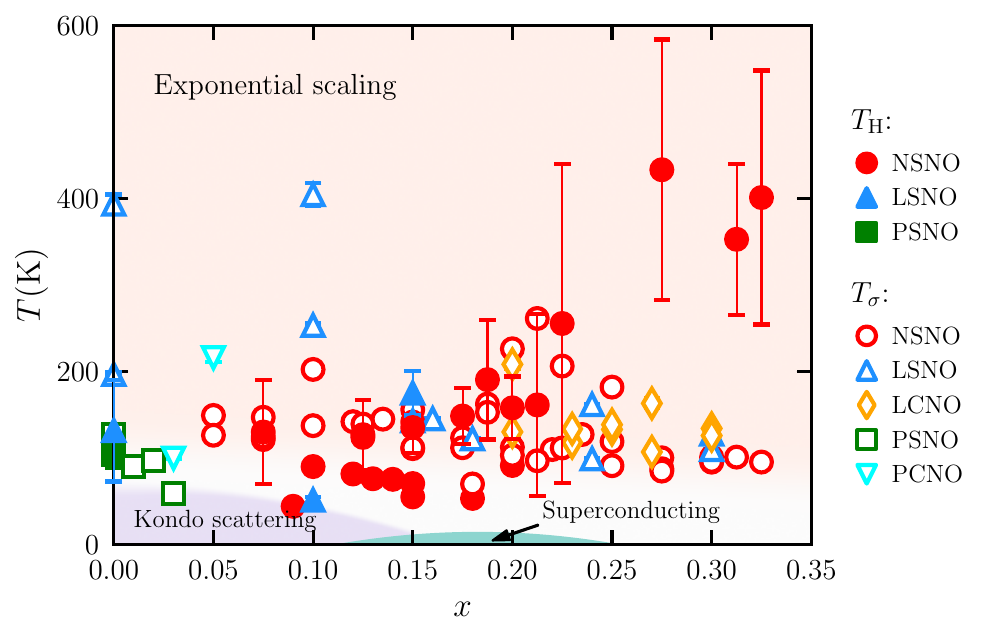}
    \caption{\textbf{Comparison of the extracted temperature scales in different infinite-layer nickelate compounds.}
    Open symbols show the extracted $T_\sigma$ from the conductivity scaling and filled symbols show the extracted $T_{\mathrm H}$ from the Hall coefficient scaling. The values of $T_\sigma$ spread over a wide range for $x\leq0.1$ and tentatively converge at higher doping, while the values of $T_\mathrm{H}$ show large error bars at high doping because of the limited temperature range for exponential fit due to large $T_\mathrm{H}$. The shaded areas indicate the exponential scaling regime, the low-temperature Kondo scattering regime, and the superconducting regime, respectively.}
    \label{fig5}
\end{figure}

\textit{Discussion.}
Figure~\ref{fig5} summarizes the extracted $T_\sigma$ and $T_\mathrm{H}$ for different compounds on the temperature-doping phase diagram. For comparison, the Kondo scattering and superconductivity regions are also shown tentatively. In contrast to the substantial differences in magnitude of other fitting parameters, the characteristic temperature scales $T_\sigma$ and $T_\mathrm{H}$ are much closer at comparable Sr doping levels, suggesting that they reflect intrinsic properties of the system. One may notice that $T_\sigma$ takes similar values of approximately 100--$200\,$K for $x\ge 0.12$ in all compounds, while spreads from 50 to 400 K at lower dopings. The latter suggests potential involvement of conduction electrons, which may contribute a temperature-dependent background that is not well subtracted in our exponential fitting. On the other hand, previous analysis of the resistivity using the Bloch-Gr\"uneisen model for a variety of scattering mechanisms fails to provide a unified explanation of the temperature dependence in different infinite-layer nickelate compounds \cite{Talantsev2023JAP}. A better subtraction of the background contribution from conduction electrons may therefore be needed for more elaborate analysis of the scaling behavior in the low-doping region. By contrast, the convergent values of $T_\sigma$ for $x\ge 0.12$ implies a universal scenario across all infinite-layer nickelates.  However, $T_\sigma$ varies only slightly with doping, while $T_\mathrm{H}$ increases rapidly in the high doping range ($x\geq0.225$). Both contrast with the cuprates, where these temperature scales typically decrease with increasing hole concentration. This may reflect some intrinsic distinction between the two systems, whose microscopic origin needs further clarification.

Nevertheless, the universal exponential scaling implies the existence of an underlying energy scale below which quasiparticles are less scattered and have a longer lifetime. In hole-doped cuprates, this energy scale is naturally associated with the pseudogap. Whether or not a similar pseudogap exists in infinite-layer nickelates is still an open question \cite{Zhao2021PRL,Sun2025SciAdv,Fan2026arXiv}. Identifying such a feature and establishing its relation to the transport properties would provide a spectroscopic basis for the shared normal-state phenomenology of infinite-layer nickelates and hole-doped cuprates.

\textit{Conclusion.}
We propose a two-component scenario to understand the transport properties of infinite-layer nickelate compounds. We find a crossover from Kondo to Mott-like behavior with increasing hole doping, and establish a universal exponential scaling in the conductivity and Hall coefficient over broad intermediate temperature and doping ranges. Our findings provide a unified picture of the normal-state transport of infinite-layer nickelates, revealing its resemblance to that of hole-doped cuprates. On the other hand, the scaling analysis of Nd-, La-, and Pr-based samples reveals similar temperature scales over the doping range $0.12\le x\le 0.3$, in contrast to their doping dependence in cuprates. This urges for more spectroscopic measurements to clarify the similarities and differences between these two superconducting families.

\paragraph{Acknowledgments.}
This work was supported by the National Natural Science Foundation of China (NSFC Grant No. 12474136).

\end{document}